\documentclass[journal,10pt]{IEEEtran}
\usepackage[T1]{fontenc}
\usepackage[utf8]{inputenc}
\usepackage{graphicx,array,booktabs,cite,url,microtype,amsmath,amssymb}
\usepackage[hidelinks]{hyperref}
\hypersetup{pdftitle={Techno-Economic Digital Twins for 6G Investment Under Cross-Domain Uncertainty},pdfauthor={Ramy Atawia}}
\begin{document}
\title{Techno-Economic Digital Twins for 6G Investment Under Cross-Domain Uncertainty}
\author{Ramy Atawia%
\thanks{R. Atawia is with Queen's University, Kingston, ON, Canada, and Novitai Inc., Ottawa, ON, Canada (e-mail: ramy.atawia@queensu.ca).}%
\thanks{The author used Claude (Anthropic) to write the simulation code, run the experiments, search the literature, prepare the figures, and draft and edit the text.}}
\maketitle
\begin{abstract}
Network digital twins are increasingly used to evaluate sixth-generation (6G) network decisions before deployment. A key challenge is uncertainty in the twin: errors in technical models can change the selected investment decision and consequently affect operator earnings. Existing studies typically model uncertainty within individual technical domains and rarely quantify its economic impact. This article presents a techno-economic framework that jointly models uncertainty in the radio, traffic, device, and customer domains, quantifies its impact on operator earnings, and evaluates two responses to uncertainty: robust planning and additional measurements of the existing network. Numerical evaluation of a 6G deployment in a dense urban area over 60 scenarios compares all approaches with the best investment plan found for each scenario. Planning that ignores uncertainty achieves only 28\%--67\% of the gain of this plan, depending on the degree of uncertainty, with radio-map uncertainty causing the largest share of the loss. Robust planning increases this range to 39\%--79\%, measuring existing sites before network planning to 62\%--78\%, and combining the two approaches to 77\%--85\%, compared with 90\% for perfect knowledge under the same computational budget. The results indicate that network measurements should be prioritized when the measurement cost is lower than their value of information.
\end{abstract}

\section{Introduction}
\label{sec:I}

Mobile operators are projected to invest USD~1.2 trillion in capital expenditures between 2025 and 2030, while annual revenue is expected to increase only from USD~1.19 to USD~1.36 trillion~\cite{r1}. This gap makes the economic justification of sixth-generation (6G) network investments as important as their technical performance. The return on these investments depends on a sequence of interdependent factors. Radio conditions determine the users that a new site can serve, while traffic demand and 6G device penetration determine the utilization of the deployed network capacity. The resulting Quality of Service (QoS) affects customer satisfaction and, consequently, customer retention and churn.

Network digital twins enable operators to evaluate network investments before deployment. In this article, a network digital twin is defined as a set of models that predicts the technical behavior of the network and the resulting economic outcomes under a candidate investment or network change. The use and management of digital twins for network operations have also been considered in 3GPP~\cite{r2}. However, the reliability of such evaluations depends on the accuracy of the underlying models. An error in any of these models can change the recommended investment and, consequently, its expected economic return.

Techno-economic studies have evaluated the cost and economic viability of 5G and 6G deployments~\cite{r3}, while scenario-based analyses have quantified the effects of uncertain demand on operator decisions~\cite{r4}. Within network planning, robust optimization has been used to account for demand uncertainty~\cite{r5}. Our previous work established probabilistic QoS guarantees under channel uncertainty~\cite{r6} and updated the uncertainty model online using a Kalman filter~\cite{r7}. For wireless digital twins, a Bayesian framework that explicitly accounts for model uncertainty provided more reliable predictions than a single model when data were limited~\cite{r8}. More recently, learned world models, which predict network evolution under sequences of actions, have been integrated with digital twins to control aerial-vehicle swarms~\cite{r9}.

Three challenges remain unresolved. First, technical and market uncertainties are typically modeled separately, although both affect network investment decisions. Second, their impact is commonly evaluated using technical performance metrics or deployment cost rather than the resulting effect on operator earnings. Third, it remains unclear how operators should balance two responses to uncertainty: making decisions that are robust to model errors and acquiring additional measurements that reduce uncertainty.

We propose an uncertainty-aware framework for 6G investment planning that integrates a techno-economic digital twin, uncertainty modeling, and robust optimization to maximize operator earnings over a multi-month planning horizon. Unlike world models designed for a specific wireless domain, the proposed framework jointly represents technical and market factors. The main contributions of this article are as follows:

\begin{itemize}
\item \textbf{Joint uncertainty modeling:} We jointly model uncertainty in the radio, traffic, device, and customer domains using a common uncertainty scale to vary, combine, and compare heterogeneous sources.
\item \textbf{Economic impact of uncertainty:} We quantify the individual and joint effects of these uncertainties on operator earnings. To the best of our knowledge, the joint economic impact of technical and market uncertainty in a network digital twin has not previously been quantified in monetary terms.
\item \textbf{Planning versus measurement:} We compare robust planning and additional network measurements, both individually and jointly, and determine the maximum measurement cost for which acquiring additional information remains economically beneficial.
\end{itemize}

\section{Techno-Economic Digital Twins and Their Uncertainty}
\label{sec:II}

This section describes the models that form the techno-economic digital twin, explains why validating these models individually is insufficient for investment planning, and identifies the main sources of uncertainty that affect the resulting decision.

\subsection{Techno-Economic Digital Twin Models}
\label{sec:II-A}

A radio digital twin predicts the data rate experienced by each user, whereas a techno-economic digital twin additionally estimates the resulting earnings of the operator. The proposed twin couples four models: 1) a radio model, which predicts the signal level at each location from every site; 2) a traffic model, which predicts the traffic load at each site; 3) a customer model, which predicts the operator's market share as a function of its quality and price relative to its rival; and 4) a financial model, which calculates the resulting earnings.

These models form a closed loop. For example, deploying a new site improves network quality and can attract additional customers. The resulting increase in traffic changes the network load and interference, which can in turn reduce the quality experienced by users. Thus, an investment decision affects the inputs to the models that determine its own economic return.

\subsection{Limitations of Single-Domain Validation}
\label{sec:II-B}

Radio models are typically validated using drive-test measurements, traffic forecasts using network counters, and customer models using churn records. Such domain-specific validation can establish the accuracy of individual models, but it does not reveal how their errors affect the investment decision. For example, accurate coverage measurements only establish whether the received signal is sufficient; the investment decision also depends on which site serves each user and the resulting data rate. A digital twin should therefore be evaluated not only by its prediction accuracy but also by the quality of the decisions it supports, consistent with the decision-focused learning perspective~\cite{r10}.

\subsection{Sources of Uncertainty and Their Impact}
\label{sec:II-C}

The main sources of uncertainty considered in this work are: 1) the radio map, because the radio model does not explicitly represent every building and other environmental effects; 2) traffic demand, which is forecast from historical observations; 3) 6G device penetration, which is not yet known; and 4) churn sensitivity, which describes how customers respond to differences in network quality and price and must therefore be estimated. The radio conditions of existing sites can be measured today, whereas the other sources depend primarily on future conditions.

This uncertainty can affect the investment decision in two ways. First, valuable candidate sites can be missed. For example, if a digital twin overlooks a row of buildings, it may overestimate the signal behind them and consequently fail to recommend a site that would provide substantial value. Second, candidate sites can be ranked incorrectly. A site with an overestimated signal may be selected ahead of another site that would generate greater value. In both cases, the operator may lose customers that a more accurate plan would have retained.

Because these models are coupled, the resulting effects of individual uncertainties are not necessarily additive. The sources of uncertainty should therefore be modeled jointly when evaluating their effect on the investment decision.

\section{Uncertainty-Aware Planning Framework}
\label{sec:III}

This section presents the proposed framework, including the uncertainty model, its impact on operator earnings, and two responses to uncertainty: robust planning and additional network measurements.

\subsection{Framework Overview}
\label{sec:III-A}

\begin{figure*}[!t]
\centering
\includegraphics[width=0.98\textwidth]{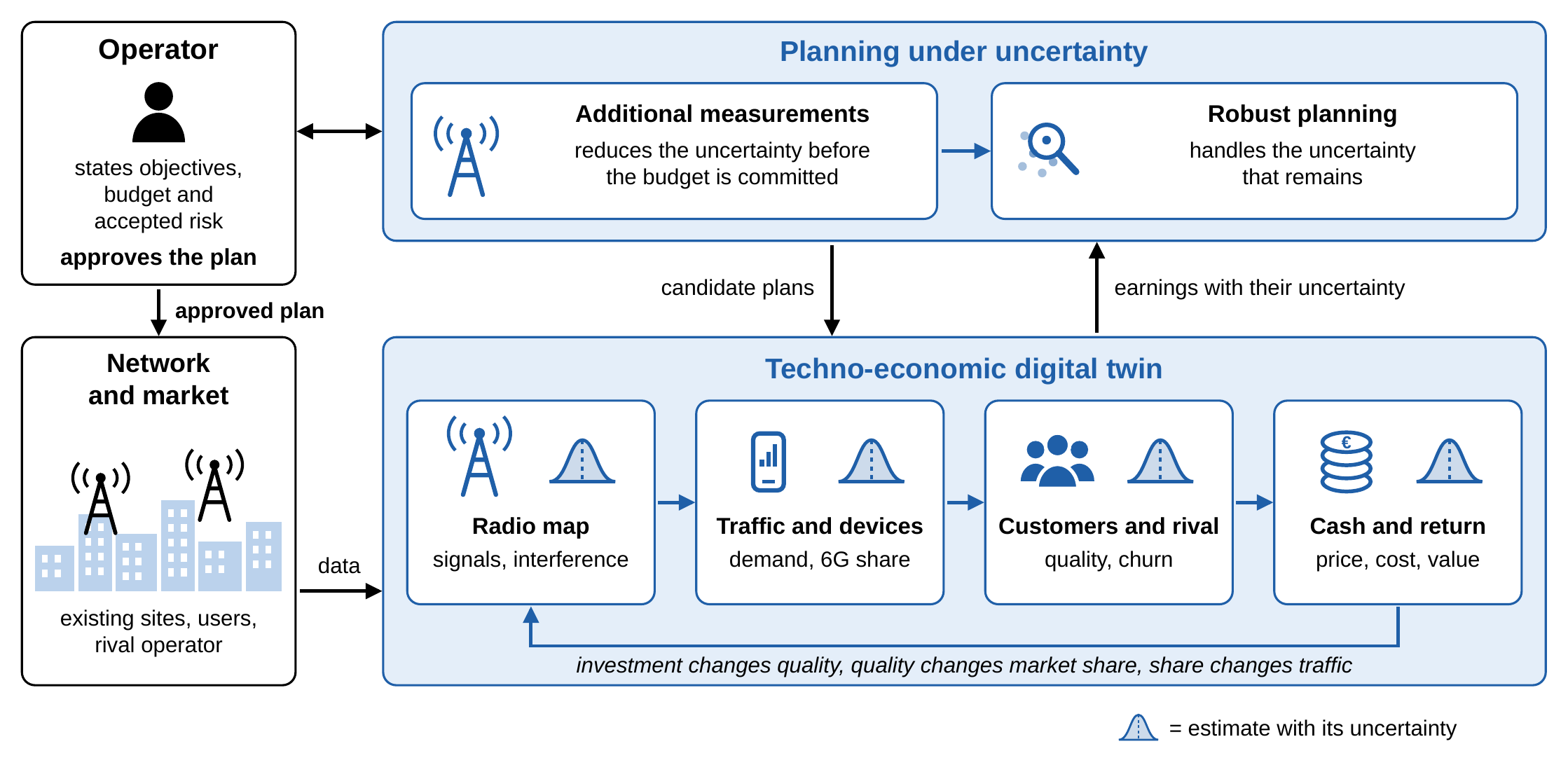}
\caption{The proposed framework for investment planning under uncertainty.}
\label{f1}
\end{figure*}

The main components of the framework are shown in Fig.~\ref{f1}. The operator specifies the investment objectives, budget, and acceptable risk. The techno-economic digital twin contains the four models described in Section~\ref{sec:II-A} and provides estimates of the relevant network and market quantities together with their associated uncertainty. The planner uses the digital twin to evaluate candidate plans and returns a plan and its residual risk for approval. Before committing the budget, the planner can also request additional measurements to reduce uncertainty.

A plan is defined as the set of network changes to which the operator commits at a given decision point. These changes differ in cost, lead time, and reversibility. 1) Site placement and vendor selection are decided over months to years and are difficult to reverse. 2) Hardware upgrades typically require weeks to months. 3) Software upgrades and features, such as carrier aggregation and dynamic spectrum sharing, can be activated within days and may require a license fee. 4) Remote electrical antenna tilting can be performed within minutes and can be reversed. The first two types of changes therefore cannot be corrected at low cost once deployed. We focus on new-site deployment and 6G upgrades to existing sites; vendor selection is outside the scope of the simulation.

\subsection{Uncertainty Modeling}
\label{sec:III-B}

The uncertain inputs of the digital twin are heterogeneous. The radio map contains received signal levels in dB, traffic demand represents a volume, 6G device penetration is a fraction, and churn sensitivity is a model coefficient. To compare and jointly vary these sources, we introduce a common uncertainty parameter, \(\delta\), referred to as the \emph{degree of uncertainty}, which scales their perturbations as follows:
\begin{equation}
{\widehat{P}}_{i,l} = P_{i,l} + \delta\,\epsilon_{i,l},\quad\quad{\widehat{\theta}}_{k} = \theta_{k}\, a_{k}^{\delta u_{k}},
\end{equation}
where \(P_{i,l}\) is the received signal from site \(i\) at location \(l\), and \(\epsilon_{i,l}\) is a zero-mean Gaussian perturbation in dB. The remaining uncertain inputs are represented by \(\theta_{k}\), where \(a_{k}\) is the maximum multiplicative deviation at \(\delta = 1\), and \(u_{k}\) is uniformly distributed over \(\lbrack - 1,1\rbrack\). Thus, \(\delta = 0\) represents perfect knowledge, whereas increasing \(\delta\) increases the magnitude of the uncertainty. Each realization defines a digital twin with a corresponding set of perturbed inputs. Joint uncertainty is obtained by perturbing all uncertain inputs simultaneously using independent draws.

\subsection{Impact of Uncertainty on Earnings}
\label{sec:III-C}

Because the coupled models in Section~\ref{sec:II-A} do not have a closed-form solution, the economic impact of uncertainty is evaluated through simulation. A plan is first selected using an uncertain realization of the digital twin and is then evaluated using a reference digital twin representing the assumed underlying network and market conditions. This separates the information available during planning from the conditions used to evaluate the resulting decision.

The gain of a plan \(x\) is defined as the additional cash and customer value obtained relative to not investing:
\begin{equation}
G(x) = C(x) - C(\varnothing) + VN\left\lbrack s(x) - s(\varnothing) \right\rbrack,
\end{equation}
where \(C\) and \(s\) denote the operator's cash and market share at the end of the planning horizon, respectively, \(V\) is the value of a customer, \(N\) is the total number of customers in the market, and \(\varnothing\) denotes the no-investment option.

\subsection{Robust Planning and Additional Measurements}
\label{sec:III-D}

\begin{figure*}[!t]
\centering
\includegraphics[width=0.92\textwidth]{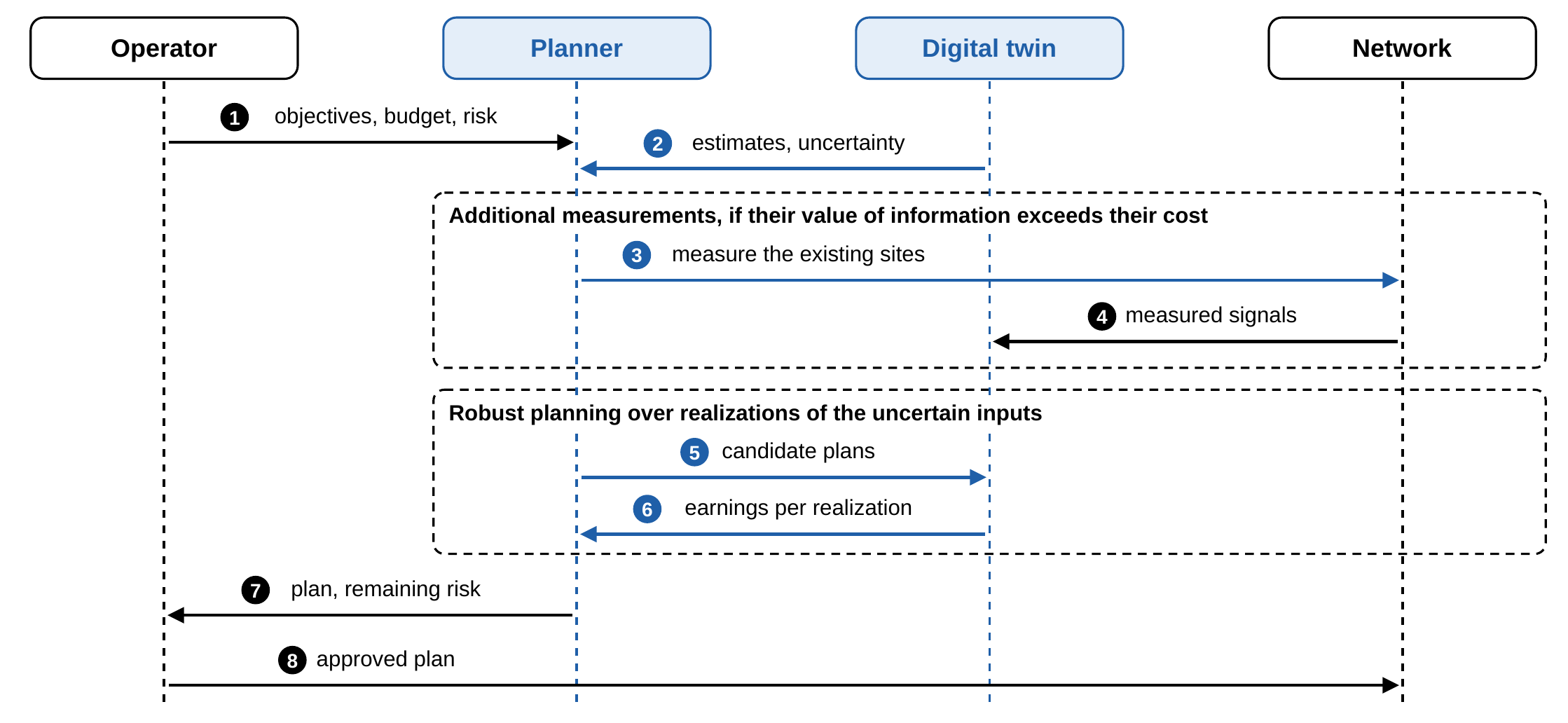}
\caption{Workflow of the two responses to uncertainty. Each response can be applied individually or sequentially. Exchanges with the digital twin and measurement requests are shown in blue.}
\label{f2}
\end{figure*}

A non-robust planner uses the digital twin estimates without explicitly accounting for their uncertainty. Two responses can be applied to address this uncertainty: robust planning and additional network measurements. They can be used individually or sequentially, as shown in Fig.~\ref{f2}.

\subsubsection{Robust Planning}

Robust planning uses scenario-based stochastic optimization. The planner generates \(S\) realizations of the uncertain inputs and forms a common candidate set from the candidates identified across these realizations. The candidates are ranked according to their average additional traffic served per euro of investment. This ranking is a computational heuristic that limits the number of plans to simulate. The plan with the highest average gain across the \(S\) realizations is selected as
\begin{equation}
x^{*} = \arg\max_{x \in \mathcal{X}}\mspace{6mu}\frac{1}{S}\sum_{j = 1}^{S}G_{j}(x),
\end{equation}
where \(\mathcal{X}\) is the set of candidate plans and \(G_{j}(x)\) is the gain of plan \(x\) under realization \(j\). A more conservative operator could instead optimize the average gain over the worst-performing realizations, while a chance constraint could limit the probability of obtaining a negative gain~\cite{r6}.

\subsubsection{Additional Network Measurements}

Additional measurements reduce uncertainty before the investment plan is selected. The operator measures the received signals from existing sites and uses these measurements to update the radio map of the digital twin. Measurements are economically justified when their \emph{value of information}, defined here as the additional earnings enabled by the updated information, exceeds their cost. Because these measurements provide information only about existing sites and do not resolve uncertainty in future sites or the other model domains, robust planning can remain beneficial after the measurements are incorporated.

\section{Performance Evaluation}
\label{sec:IV}

\subsection{Simulation Setup}
\label{sec:IV-A}

The techno-economic digital twin is evaluated over a 3-km-radius area centered in Milan, using a grid of 509 squares with a side length of 235 m and 28 existing sites. The model parameters are summarized in Table~\ref{tI}, where published values are given in parentheses and values without a reference are assumed. The radio model uses the 3GPP urban macro path-loss model~\cite{r11} with load-coupled interference, such that a busier site produces greater interference. 6G devices fall back to 5G when 6G coverage is unavailable. Customer choice follows a logit model in which the probability of selecting the operator is a logistic function of the differences in network quality and price relative to the rival, with churn sensitivity determining the slope. The rival improves its quality and reduces its price each quarter in proportion to its lost market share.

Cash accounts for revenue, the costs listed in Table~\ref{tI}, and monthly operating costs per site and per MHz. Discounting, depreciation, and spectrum licensing costs are not considered. The planning horizon is 90 days. Within this horizon, none of the schemes recovers its investment through cash alone on average. Market share is therefore assigned a value corresponding to three years of revenue, reflecting the continued revenue from retained customers. Planning horizons of 240 and 330 days are also evaluated in Section~\ref{sec:IV-C}.

\begin{table}[!t]
\caption{Summary of Model Parameters}
\label{tI}
\centering\footnotesize\setlength{\tabcolsep}{3pt}\renewcommand{\arraystretch}{1.15}
\begin{tabular}{@{}>{\raggedright\arraybackslash}p{.17\linewidth}>{\raggedright\arraybackslash}p{.50\linewidth}>{\raggedright\arraybackslash}p{.25\linewidth}@{}}
\toprule
\textbf{Parameter} & \textbf{Value} & \textbf{Uncertainty} \\
\midrule
Path loss & 3GPP urban macro~\cite{r11} & 6.9 dB mean (5.5--7.5 dB~\cite{r12}), 5.8 dB median \\
Spectrum & 5G: 100 MHz at 3.5 GHz; 6G upgrade: 100 MHz at 7 GHz & --- \\
6G blockage & Half of the links 20 dB weaker & --- \\
Traffic & 20 GB/customer/month (30 GB in Western Europe~\cite{r13}) & Up to 1.2× \\
6G devices & 30\% of traffic (8\% worldwide in 2032~\cite{r13}) & Up to 2× \\
Customers & 450,000; at equal offers, 8\% reconsider and 4\% leave monthly (1.5\% leave~\cite{r14}) & Churn sensitivity, up to 2× \\
Price & EUR~6/month + EUR~0.2/GB; approximately EUR~10 total (EUR~10.6~\cite{r14}) & --- \\
Customer value & EUR~360 (three years of revenue) & --- \\
Costs & Site: EUR~150,000 (EUR~50,000--250,000 per base station~\cite{r15}); 6G upgrade: EUR~160,000 & --- \\
\bottomrule
\end{tabular}
\end{table}

The radio offset is held constant over 300-m blocks because a missed building is assumed to shadow an area rather than an individual point. The offsets are independent across blocks and sites. The effect of this assumed block size is evaluated in Section~\ref{sec:IV-C}. The mean absolute offset of 6.9 dB is comparable to the 5.5--7.5 dB reported by drive tests for a calibrated 3GPP model~\cite{r12}. Traffic varies by an average of 9\%, consistent with the 9\% error reported for a global forecast after six years~\cite{r13}.

The results are averaged over 60 scenarios that differ in total traffic, the locations of three districts with rapid traffic growth, churn sensitivity, and prior investments. The grid, site locations, and traffic demand are synthetic and are intended only to approximate central Milan. The simulation code and data are available from the author upon request.

\subsection{Evaluation Metrics and Scheme Definitions}
\label{sec:IV-B}

The main evaluation metric is the \emph{optimality gap}, defined as the difference between the average gain of the best-known plans and that of the evaluated plans, expressed as a percentage of the former. The best-known plan for each scenario is obtained through an extended search on the reference digital twin, with an average of 444 simulations and 66 candidates, or from any better plan identified in this study. The best-known plan is not guaranteed to be globally optimal. We also report the \emph{probability of loss}, defined as the percentage of scenarios in which a plan produces less gain than the no-investment option.

The evaluated schemes are as follows:

\begin{itemize}
\item \emph{\textbf{nonRobust:}} The planner ignores uncertainty. Candidate sites consist of locations where the busiest hour exceeds 85\% loading and up to 12 locations where traffic is lost. Candidates are ranked by additional traffic served per euro of investment, and plans of different lengths are evaluated using 20 simulations.
\item \emph{\textbf{robustOnly:}} The plan is selected using the sample-average optimization in (3) over 20 uncertainty realizations, requiring an average of 343 simulations.
\item \emph{\textbf{measuredNonRobust:}} The received signals of the 28 existing sites are first measured, after which the \emph{nonRobust} scheme is applied. The measurements are assumed to be exact, immediate, and free unless otherwise stated.
\item \emph{\textbf{measuredRobust:}} The \emph{robustOnly} scheme is applied after the same measurements.
\item \emph{\textbf{perfectKnowledge:}} The \emph{nonRobust} scheme is applied to the reference digital twin. This represents perfect information but not an exhaustive search. It uses 20 simulations unless equal computing is specified, in which case it uses the 343 simulations of \emph{robustOnly}.
\end{itemize}

All schemes use the same random draws and are therefore compared pairwise. The 95\% confidence intervals are percentile-bootstrap intervals over the scenarios; a difference is considered inconclusive when its interval includes zero. Solver settings were fixed using 20 additional scenarios. Expected trends were specified before running the simulations; most were observed, while exceptions are discussed in Section~\ref{sec:IV-C}.

The best-known plans achieve an average gain of EUR~8.49 million. The \emph{perfectKnowledge} scheme achieves 83\% of this gain, corresponding to a 17\% optimality gap. At equal computing, the gap decreases to 10\%. For a smaller problem with 10 given candidates, the gap relative to an exhaustive search over all 1024 plans is only 1.0\%, averaged over 60 additional scenarios.

\subsection{Simulation Results}
\label{sec:IV-C}

\subsubsection{Impact of Individual and Joint Uncertainty}

We first examine the scenario closest to the average loss at an uncertainty degree of 1. In this scenario, the digital twin estimates the strongest signal with a median error of 5.5 dB and identifies a different serving site in 44\% of the grid squares. Consequently, \emph{nonRobust} selects eight new sites without an upgrade, whereas \emph{perfectKnowledge} selects four new sites and upgrades five existing sites, with only one new site common to both plans. The resulting gain is reduced by 85\%.

\begin{figure}[!t]
\centering
\includegraphics[width=0.98\columnwidth]{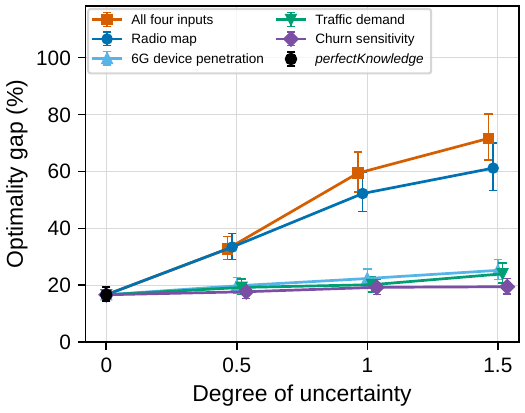}
\caption{Optimality gap of \emph{nonRobust} when one input is uncertain and when all four inputs are uncertain. Results are averaged over 60 scenarios with 95\% confidence intervals.}
\label{f3}
\end{figure}

Fig.~\ref{f3} shows the optimality gap when each input is uncertain individually and when all four inputs are uncertain jointly. The gap increases with the uncertainty degree, but the effect varies substantially across domains. At a degree of 1, radio-map uncertainty increases the loss by 36\% of the best-known gain relative to \emph{perfectKnowledge}, compared with 6\% for 6G device penetration, 4\% for traffic demand, and 3\% for churn sensitivity. The larger effect of the radio map results from its influence on both candidate generation and candidate ranking, combined with its spatially varying error. This ranking remains unchanged over the uncertainty ranges considered in Table~\ref{tI}.

Under joint uncertainty, the additional loss reaches 16\%, 43\%, and 55\% at uncertainty degrees of 0.5, 1, and 1.5, respectively. At a degree of 1, \emph{nonRobust} has a 23\% probability of loss. The sum of the individual losses exceeds the joint loss at degrees of 0.5 (24\% versus 16\%) and 1.5 (63\% versus 55\%), whereas the difference at a degree of 1 is inconclusive. Thus, individual validation identifies the most influential model but does not quantify the combined economic impact of uncertainty. At a degree of 1, an exact radio map recovers 33 of the 43 percentage points of the uncertainty-induced loss, whereas correcting any of the other inputs recovers at most 5 percentage points.

\subsubsection{Robust Planning and Additional Measurements}

\begin{figure}[!t]
\centering
\includegraphics[width=0.98\columnwidth]{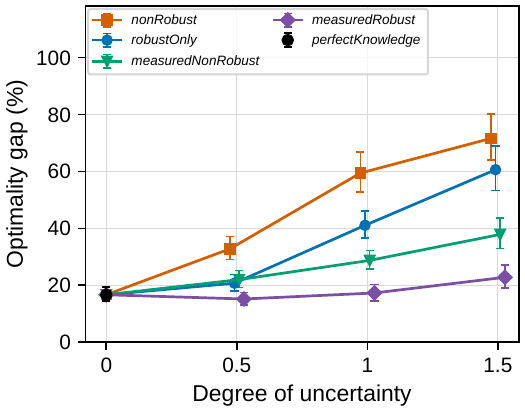}
\caption{Optimality gap of the evaluated schemes under joint uncertainty in all four inputs. Results are averaged over 60 scenarios with 95\% confidence intervals.}
\label{f4}
\end{figure}

Fig.~\ref{f4} shows the optimality gap of the evaluated schemes under joint uncertainty. The \emph{robustOnly} scheme reduces the optimality gap relative to \emph{nonRobust} by 12, 18, and 11 percentage points at uncertainty degrees of 0.5, 1, and 1.5, respectively. This improvement is not explained by the additional computation alone: \emph{nonRobust} with the same number of simulations reduces the gap by only 0.1 percentage points at a degree of 1. In contrast, \emph{nonRobust} using the candidate set generated by \emph{robustOnly} reduces the gap by 18 percentage points. Thus, a substantial part of the benefit of \emph{robustOnly} comes from identifying valuable sites that a single digital-twin realization misses.

At a degree of 0.5, \emph{measuredNonRobust} and \emph{robustOnly} achieve similar performance. At higher uncertainty degrees, however, \emph{measuredNonRobust} outperforms \emph{robustOnly} by 12 percentage points at degree 1 (9--16) and by 23 percentage points at degree 1.5 (16--29), because the measurements remove a substantial portion of the dominant radio uncertainty.

The \emph{measuredRobust} scheme achieves 85\%, 83\%, and 77\% of the best-known gain at degrees of 0.5, 1, and 1.5, respectively. These values are 6, 8, and 13 percentage points below the 90\% achieved by \emph{perfectKnowledge} at equal computing. The two responses are therefore complementary. At a degree of 1, \emph{measuredRobust} outperforms \emph{measuredNonRobust} by 11 percentage points (8--15). At a degree of 1.5, the probability of loss decreases from 37\% for \emph{nonRobust} to 27\% for \emph{robustOnly}, 5\% for \emph{measuredNonRobust}, and 0\% for \emph{measuredRobust}.

In terms of telecom metrics, \emph{robustOnly} increases the mean data rate by 59\% and reduces the mean delay by 54\%, compared with 53\% and 59\%, respectively, for \emph{perfectKnowledge}. Despite its higher data rate, \emph{robustOnly} achieves only 59\% of the best-known gain, compared with 83\% for \emph{perfectKnowledge}. This difference results from \emph{robustOnly} spending 39\% more while achieving a smaller market-share gain.

\subsubsection{Value and Quality of Additional Measurements}

The additional gain obtained by \emph{measuredNonRobust} represents the maximum measurement cost that can be justified by the resulting information. This value corresponds to 11\%, 31\%, and 34\% of the best-known gain at uncertainty degrees of 0.5, 1, and 1.5, respectively, equivalent to the cost of approximately 6, 17, and 19 new sites. These values represent upper bounds because the simulations assume that the measurements are exact.

\begin{figure}[!t]
\centering
\includegraphics[width=0.95\columnwidth]{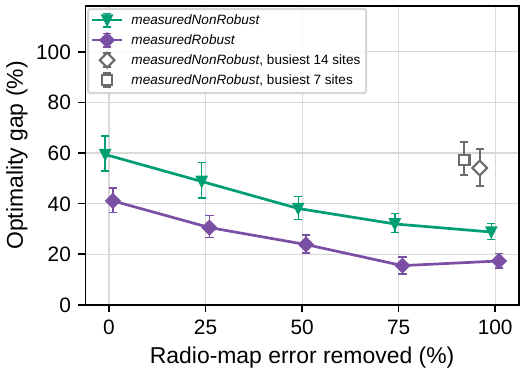}
\caption{Optimality gap under joint uncertainty at a degree of 1 for different percentages of the radio-map error removed by measuring the existing sites. Open markers denote exact measurements of only the busiest sites. Results are averaged over 60 scenarios with 95\% confidence intervals.}
\label{f5}
\end{figure}

Fig.~\ref{f5} shows that the optimality gap decreases as the measurements remove more of the radio-map error at the existing sites, where 0\% denotes no measurements and 100\% denotes exact measurements. Removing half of the error already provides 70\% of the benefit obtained from exact measurements. Moreover, \emph{measuredRobust} achieves 69\%, 76\%, and 85\% of the best-known gain when 25\%, 50\%, and 75\% of the error is removed, respectively, compared with 51\%, 62\%, and 68\% for \emph{measuredNonRobust}. The difference between \emph{measuredRobust} with 75\% of the error removed and with exact measurements is inconclusive.

With only half of the radio-map error removed, \emph{measuredRobust} outperforms \emph{measuredNonRobust} with exact measurements by 5 percentage points (1--9). In contrast, exact measurements of only the 14 busiest sites provide 17\% of the benefit of measuring all sites. This result reflects the dependence of new-site selection on the received signals from neighboring sites across the network.

\subsubsection{Sensitivity to the Uncertainty Model}

The \emph{robustOnly} scheme requires an estimate of the uncertainty degree, which may itself be inaccurate. When the assumed degree is half of the actual degree, \emph{robustOnly} still outperforms \emph{nonRobust} by 20 percentage points (12--29). When the assumed degree is twice the actual degree, however, the difference is inconclusive. When the digital twin is exact, \emph{robustOnly} loses 10 percentage points relative to \emph{perfectKnowledge}, representing the cost of robustness.

We also vary the assumed spatial correlation of radio uncertainty. When the planner assumes blocks of 100 m or 900 m instead of the actual 300 m, \emph{robustOnly} achieves 61\% and 56\% of the best-known gain, respectively, compared with 59\% when the correct spatial pattern is used. These differences are inconclusive. Nevertheless, \emph{robustOnly} continues to outperform \emph{nonRobust} by 20 and 16 percentage points, respectively.

\subsubsection{Sensitivity to Market Parameters}

We repeat the simulations at an uncertainty degree of 1 for the first 30 scenarios, with the loss expressed relative to the gain of \emph{perfectKnowledge}. Joint uncertainty reduces the gain by 50\% under the parameters in Table~\ref{tI}, by 64\% and 36\% when customer value is halved and doubled, respectively, and by 63\% when the planning horizon is extended to 330 days. In all cases, the radio map remains the dominant source of uncertainty, and the ordering of \emph{nonRobust}, \emph{robustOnly}, and \emph{measuredNonRobust} is unchanged, although the difference between the last two is inconclusive when customer value is doubled.

We next use published market values, with a monthly churn of 1.5\% at equal offers~\cite{r14}, a planning horizon of 240 days, and 33 GB and EUR~10.7 per customer and month, close to the values in~\cite{r13} and~\cite{r14}. In a mature market, where 6G devices generate 30\% of traffic, the loss is 78\% for \emph{nonRobust}, 54\% for \emph{robustOnly}, 22\% for \emph{measuredNonRobust}, and 12\% for \emph{measuredRobust}. In an early market, where 6G devices generate only the 8\% expected in 2032~\cite{r13}, neither \emph{nonRobust} nor \emph{robustOnly} achieves a positive average gain, whereas the loss is 19\% for \emph{measuredNonRobust} and 2\% for \emph{measuredRobust}. The radio map remains the dominant source of uncertainty in both markets.

\section{Open Research Directions}
\label{sec:V}

The results raise four directions for future research.

\begin{itemize}
\item \textbf{Measurement versus modeling.} Measurements reduce uncertainty locally, whereas improved models can reduce it across the network. Future work should jointly optimize where to measure, measurement accuracy, model-improvement effort, and their costs.
\item \textbf{Multi-stage investment and information value.} Operators can invest part of the budget, observe the resulting network, and use the new information to guide subsequent investments. This creates a sequential optimization problem in which investment and information value must be optimized jointly.
\item \textbf{Telecom world models.} Learned world models could accelerate the evaluation of sequences of network actions and connect investment planning with real-time operation. A key challenge is to represent physical, operational, and economic dynamics together while preserving uncertainty.
\item \textbf{Agentic and interoperable planning.} Agents based on Large Language Models (LLMs) could formulate planning problems and coordinate the digital twin, optimization solver, and operator. Open interfaces such as the Model Context Protocol (MCP) could enable interoperability across vendors, but common representations of actions, constraints, economic gain, and uncertainty are still needed.
\end{itemize}

\section{Conclusion}
\label{sec:VI}

This article presented an uncertainty-aware framework for 6G investment planning based on a techno-economic digital twin. The framework jointly represents uncertainty in the radio, traffic, device, and customer domains and evaluates its effect on operator earnings rather than on technical metrics alone.

The simulations show that uncertainty can substantially change the selected investment plan. Under joint uncertainty, the economic loss reaches 55\% of the best-known gain in the evaluated dense-urban scenarios, with radio-map uncertainty contributing the largest share. Robust planning recovers part of this loss without acquiring new data, while measurements of existing sites provide greater benefit when radio uncertainty is high. Combining measurements with robust planning achieves 77\%--85\% of the best-known gain, compared with 90\% for perfect knowledge at equal computing.

Additional computation alone does not recover valuable candidate sites missed by an uncertain digital twin, while partial measurements can provide most of the benefit of exact measurements. These findings suggest that network digital twins should be evaluated not only by prediction accuracy, but by the quality and economic value of the decisions they support.

For operators, the resulting planning problem is therefore not simply whether to trust the digital twin. It is how to allocate limited resources among measurement, modeling, computation, and robustness to obtain the highest economic value under uncertainty.

\end{document}